\documentclass[amsmath,amssymb,superscriptaddress,nobalancelastpage,aps,prl,twocolumn]{revtex4-1}

\usepackage[utf8]{inputenc}
\usepackage{graphicx}
\usepackage{bm}
\usepackage{amsmath}
\usepackage{amssymb}
\usepackage{hyperref}
\usepackage{subfigure}
\usepackage{setspace}
\usepackage{float}
\usepackage{multirow}
\usepackage{booktabs}
\usepackage{varioref}
\usepackage{xr-hyper}
\usepackage[dvipsnames]{xcolor}
\usepackage{nicefrac}
\usepackage{xfrac}
\usepackage{hyperref}
\hypersetup{colorlinks,linkcolor=blue,urlcolor=blue,citecolor=blue}
\usepackage{ulem}
\usepackage{siunitx}
\usepackage{graphicx}
\usepackage{dcolumn}
\usepackage{braket}
\usepackage{wasysym}
\usepackage{textcomp}
\usepackage{siunitx}

\newcommand{\LNOftt}{La$_4$Ni$_3$O$_{10}$}
\newcommand{\PNOftt}{Pr$_4$Ni$_3$O$_{10}$}
\newcommand{\LNOfts}{La$_3$Ni$_2$O$_{7}$}

\usepackage{etoolbox}
\makeatletter
\AtBeginDocument{%
  \patchcmd{\NAT@sort@cites}
    {\expandafter\immediate\expandafter\write\expandafter\@auxout
      \expandafter{\expandafter\string\expandafter\citation\expandafter{\NAT@cite@list}}}
    {\protected@write\@auxout{}{\string\citation{\NAT@cite@list}}}
    {}{}%
}
\makeatother

\begin{document}
\setstretch{1.08}

\author{Ying~Chan}
\affiliation{Department of Physics, The Chinese University of Hong Kong, Shatin, Hong Kong, China}

\author{Yuehong~Li}
\affiliation{Department of Physics, The Chinese University of Hong Kong, Shatin, Hong Kong, China}

\author{Sze~Tung~Li}
\affiliation{Department of Physics, The Chinese University of Hong Kong, Shatin, Hong Kong, China}

\author{Yujie~Yan}
\affiliation{Department of Physics, The Chinese University of Hong Kong, Shatin, Hong Kong, China}

\author{Tianren~Wang}
\affiliation{Department of Physics, The Chinese University of Hong Kong, Shatin, Hong Kong, China}

\author{Yuetong Wu}
\affiliation{Department of Physics, The Chinese University of Hong Kong, Shatin, Hong Kong, China}

\author{Enkang Zhang}
\affiliation{State Key Laboratory of Surface Physics and Department of Physics, Fudan University, Shanghai,
200433, China}

\author{Lixing Chen}
\affiliation{State Key Laboratory of Surface Physics and Department of Physics, Fudan University, Shanghai,
200433, China}

\author{Jun Okamoto}
\affiliation{National Synchrotron Radiation Research Center, Hsinchu 30076, Taiwan}

\author{Hsiao-Yu~Huang}
\affiliation{National Synchrotron Radiation Research Center, Hsinchu 30076, Taiwan}

\author{Di-Jing~Huang}
\affiliation{National Synchrotron Radiation Research Center, Hsinchu 30076, Taiwan}

\author{Jun~Zhao}
\email{zhaoj@fudan.edu.cn}
\affiliation{State Key Laboratory of Surface Physics and Department of Physics, Fudan University, Shanghai,
200433, China}

\author{Qisi~Wang}
\email{qwang@cuhk.edu.hk}
\affiliation{Department of Physics, The Chinese University of Hong Kong, Shatin, Hong Kong, China}
\affiliation{State Key Laboratory of  Quantum Information Technologies and Materials, The Chinese University of Hong Kong, Shatin, Hong Kong, China}

\title{Orbital hybridization, electron--phonon coupling and magnetic excitations\texorpdfstring{\\}{ }in trilayer nickelates}

\begin{abstract}
In Ruddlesden--Popper nickelates, rare-earth substitution changes the superconducting transition temperature. 
To examine how the underlying magnetic and electronic correlations evolve, we compare trilayer \PNOftt{} and \LNOftt{} using X-ray absorption spectroscopy and resonant inelastic X-ray scattering. In \PNOftt{}, magnetic excitations at the Ni $L_3$-edge exhibit a bandwidth of 60~meV, comparable to that of \LNOftt{}. At the O $K$-edge, we observe a pronounced bond-buckling mode near 40~meV, indicating substantial electron--phonon coupling and providing a basis for clarifying its role in superconductivity and density-wave order.
The X-ray absorption prepeak and orbital excitations indicate stronger planar but weaker out-of-plane Ni--O hybridization in \PNOftt{}. This contrast reveals orbital-dependent effects of rare-earth substitution.
Despite their comparable magnetic energy scales, the two compounds exhibit appreciably different optimal $T_c$. Our results therefore suggest that other factors, including orbital-dependent hybridization and competition with density-wave order, may also influence superconductivity in trilayer nickelates.
\end{abstract}

\maketitle

The discovery of superconductivity in multilayer Ruddlesden--Popper (RP) nickelates has established a new family of high-temperature superconductors~\cite{sun_signatures_2023,zhu_superconductivity_2024}. In bulk single crystals, pressure induces superconductivity with transition temperatures ($T_c$) up to 80~K in bilayer \LNOfts\ and 30~K in trilayer \LNOftt~\cite{sun_signatures_2023,zhu_superconductivity_2024}. 
Pressure-induced superconductivity has also been reported in hybrid stacking structures, including the monolayer--trilayer (1313) polymorph of La$_3$Ni$_2$O$_7$~\cite{huang_monolayer_trilayer_2026} and the monolayer--bilayer (1212) compound La$_5$Ni$_3$O$_{11}$~\cite{shi_hybrid_2025}.
Recently, ambient-pressure superconductivity has been reported in epitaxial bilayer nickelate films~\cite{ko_signatures_2025,zhou_ambient_2025}, with onset transition temperatures subsequently exceeding 60~K~\cite{zhou_superconductivity_2026}.
The shared structural motifs but widely varying $T_c$ among multilayer nickelates offer an opportunity to identify the key factors governing their superconductivity.

\begin{figure*}[htb]
    \centering
    \includegraphics[width=\textwidth]{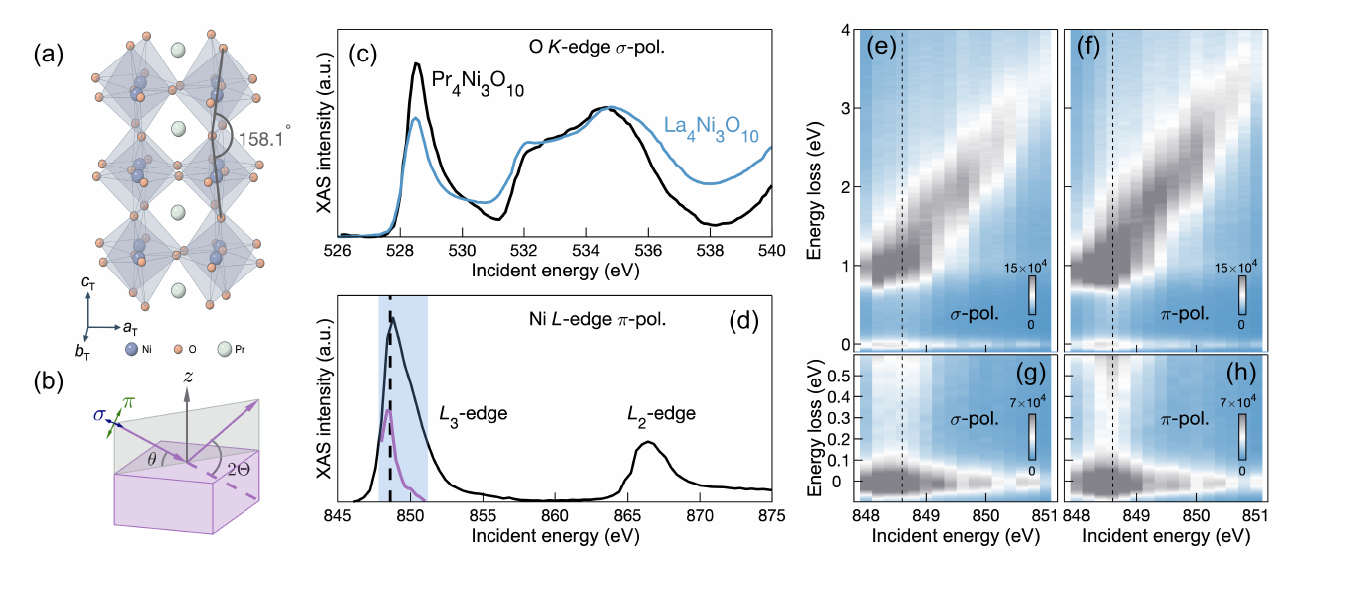}
    \caption{\textbf{X-ray absorption and incident-energy-dependent RIXS of \PNOftt{}.} (a) Crystal structure of \PNOftt. The grey arc indicates the out-of-plane Ni--O--Ni bond angle~\cite{zhang_high_2020}. (b) Schematic of RIXS scattering geometry. (c) O $K$-edge XAS of \PNOftt{} (black) and \LNOftt{} (blue), measured with $\sigma$ polarization at normal incidence. The \LNOftt{} data are reproduced from our previous report~\cite{chan_2026_collective}. (d) Ni $L$-edge XAS measured at normal incidence.  The blue shaded window denotes the incident energy window of the maps in (e)-(h). The purple line indicates the integrated RIXS intensity in (h). (e),(f) Incident-energy-dependent RIXS maps measured with $\sigma$ and $\pi$ polarization and small incidence angle [$\theta=31^\circ$, $\mathbf{Q}_{\parallel}= (0.35,0)$]. The low-energy parts are enlarged and shown in
    (g),(h). Vertical dashed lines indicate the energies for the momentum-dependent RIXS measurements.}
    \label{fig:fig1}
\end{figure*}

Different from cuprates~\cite{lee_doping_2006}, multilayer nickelates exhibit a multiband electronic structure with both Ni $d_{x^2-y^2}$ and $d_{z^2}$ states contributing near the Fermi level~\cite{chen_electronic_2024,li_fermiology_2017}. It has been proposed that hybridization between Ni $d_{z^2}$ and apical O $2p_z$ orbitals mediates strong interlayer coupling between Ni sites in adjacent layers of corner-sharing NiO$_6$ octahedra~\cite{sun_signatures_2023,chen_electronic_2024}.
Consistent with this picture, resonant inelastic X-ray scattering (RIXS) and inelastic neutron scattering (INS) studies of \LNOfts\ at ambient pressure reveal a dominant antiferromagnetic effective exchange interaction along the $c$ axis within the bilayer~\cite{chen_electronic_2024,chen_single_stripe_2026}. Considering the layer dependence of $T_c$, these results align with theoretical proposals in which interlayer magnetic interactions play an important role in superconductivity~\cite{zhu_superconductivity_2024,maier_interlayer_2026}. However, the microscopic origin of this magnetism remains unresolved. 
With the proposed theoretical interpretations based on interacting local moments~\cite{yang_magnetism_2026,wang_magnetic_2026} or collective fluctuations of an itinerant spin-density-wave state~\cite{mei_itinerant_2026,zhan_magnetic_2026}, examining how the magnetic excitations evolve with the electronic structure is therefore essential to identifying the origins of the magnetism and its relevance to superconductivity in multilayer nickelates.

Rare-earth substitution provides an effective approach to tune superconductivity in RP nickelates. In the bilayer system, Pr substitution suppresses intergrowths and enables bulk superconductivity in pressurized La$_2$PrNi$_2$O$_7$~\cite{wang_bulk_2024}, while Sm-substituted single crystals exhibit an onset $T_c$ up to $96$~K~\cite{li_bulk_2026}. In Nd-substituted La$_{3-x}$Nd$_x$Ni$_2$O$_7$, superconducting signatures extend to about $100$~K~\cite{qiu_high-temperature_2026}. Studies of epitaxial lanthanide-substituted bilayer nickelate films further demonstrate that lanthanide substitution and hydrostatic pressure can affect $T_c$ differently, highlighting the sensitivity of superconductivity to the specific lattice distortions involved~\cite{osada_bridging_2026}. In the trilayer nickelates, \PNOftt{} exhibits bulk superconductivity under pressure with a maximum onset $T_c$ of 40~K, appreciably higher than the 30~K reported for \LNOftt~\cite{zhang_bulk_2025,zhu_superconductivity_2024}.
Angle-resolved photoemission spectroscopy (ARPES) measurements reveal reduced coherence and spectral weight of the Ni $d_{z^2}$ band in \PNOftt{} compared with \LNOftt, while the $d_{x^2-y^2}$ bands remain coherent in both compounds~\cite{li_orbital_differentiation_2026}. 
Although both materials host intertwined charge and spin density waves~\cite{zhang_intertwined_2020,samarakoon_bootstrapped_2023}, ARPES measurements reveal a smaller density-wave gap in \PNOftt~\cite{li_orbital_differentiation_2026}. Moreover, coupling between the Pr and Ni sublattices induces Pr moments and drives a low-temperature crossover to three-dimensional spin order~\cite{samarakoon_bootstrapped_2023}.
These differences motivate the comparison of the electronic structure, lattice dynamics, and magnetic interactions across multilayer nickelates with different rare-earth compositions to identify the microscopic changes associated with superconductivity.

Here, we combine X-ray absorption spectroscopy (XAS) and RIXS at the Ni $L_3$- and O $K$-edges to investigate the electronic structure and low-energy excitations of \PNOftt{} single crystals, and systematically compare the results with those for \LNOftt{} to elucidate the effects of rare-earth substitution.
At the Ni $L_3$-edge, magnetic excitations with a bandwidth of about $60$~meV are observed, which is comparable to that of \LNOftt{}. A corresponding bimagnon continuum is observed near 110--120~meV at both edges. The O $K$-edge spectra also reveal a non-dispersive bond-buckling phonon mode at $40$~meV in both compounds.
The enhanced O $K$-edge XAS prepeak at normal incidence supports stronger planar O $p_{x,y}$--Ni $d_{x^2-y^2}$ hybridization in \PNOftt{}. The O $K$-edge RIXS spectra retain a prominent planar orbital response near 0.4~eV, whereas the weaker out-of-plane orbital feature near 1.1~eV may reflect greater octahedral tilting associated with the smaller Pr$^{3+}$ ionic radius~\cite{huangfu_correlation_2020}.
These observations reveal an orbital-dependent evolution in Ni--O hybridization despite the comparable magnetic energy scales, highlighting the role of multiorbital effects in understanding nickelate superconductivity~\cite{xu_collapse_2025,qin_high-tc_2023,wang_highly_2025}.

\begin{figure}[htb]
    \centering
    \includegraphics[width=\columnwidth,height=0.58\textheight,keepaspectratio]{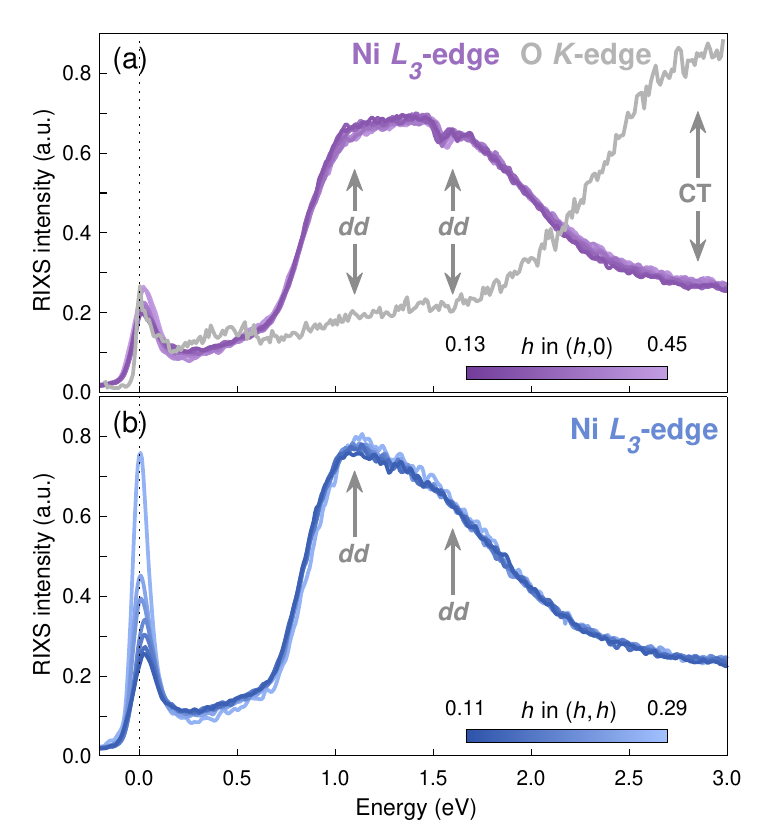}
    \caption{\textbf{Orbital excitations and quasielastic scattering in \PNOftt{}.} (a) Ni $L_3$-edge RIXS spectra measured along $(h,0)$ with $\pi$-polarized incident X-rays, shown in shades of purple. A representative O $K$-edge spectrum (grey) is overlaid for comparison. (b) Ni $L_3$-edge RIXS spectra measured along $(h,h)$ with $\pi$-polarized incident X-rays, shown in shades of blue. The color bars indicate the momentum coordinate $h$. Arrows mark the $dd$ and charge-transfer (CT) excitations.}
    \label{fig:fig2}
\end{figure}

\begin{figure*}[htb]
    \centering
    \includegraphics[width=\textwidth]{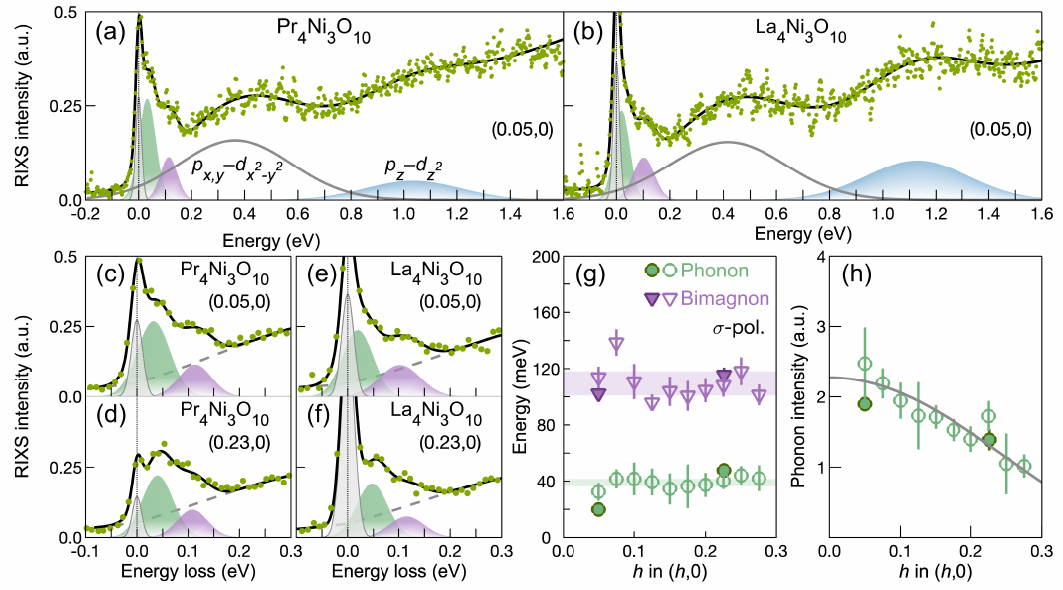}
    \caption{\textbf{Bimagnon, orbital and lattice excitations observed at O $K$-edge for \PNOftt{} and \LNOftt{}.} (a),(b) Representative RIXS spectra measured at the O $K$-edge with $\sigma$-polarized X-rays in \PNOftt{} and \LNOftt{}, respectively. Each spectrum is fitted with six components: five Gaussians for elastic scattering (grey shades), excitations of $\sim 40$~meV (green) and $\sim 110$~meV (purple), and orbital excitations at $\sim0.4$~eV (grey line) and $\sim1$~eV (blue), with a linear background. (c)-(f) Low-energy regions of the binned RIXS spectra and corresponding fits for \PNOftt{} and \LNOftt{}. (g) Extracted peak energies along $(h,0)$. The green and purple shaded bands indicate the mean energies and associated uncertainties, $\omega_{\mathcal{O}1}=39.0\pm2.7$~meV and $\omega_{\mathcal{O}2}=109.6\pm8.7$~meV, respectively. (h) Momentum dependence of the spectral weight of the phonon peak at $\omega_{\mathcal{O}1}$. The grey line is a fit to $\cos^2(\pi h)$ with a scale factor. Solid markers in (g) and (h) denote the peak positions and phonon spectral weights, respectively, for \LNOftt{} at $\mathbf{Q}_{\parallel}=(0.05,0)$ and $(0.23,0)$.}
    \label{fig:fig3}
\end{figure*}

\begin{figure}[htb]
    \centering
    \includegraphics[width=\columnwidth]{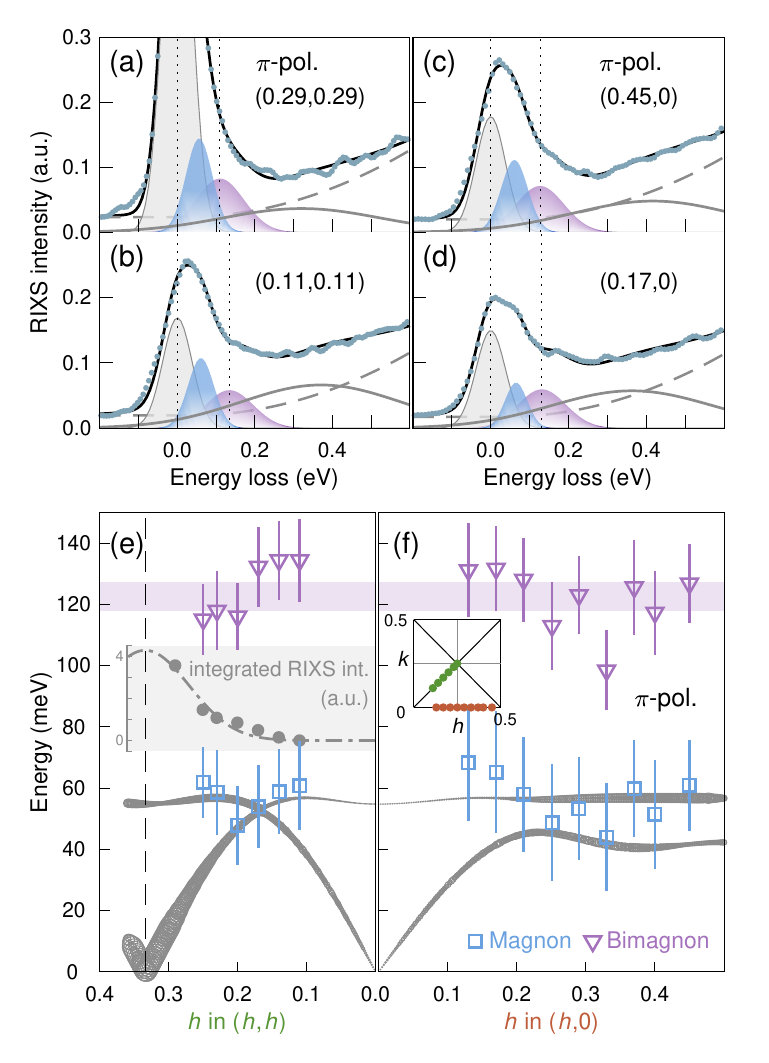}
    \caption{\textbf{Magnon and bimagnon excitations measured at the Ni $L_3$-edge for \PNOftt{}}. (a)-(d) Representative RIXS spectra with fits to the low-energy excitations. The fits comprise four Gaussians for the elastic line (grey shade), magnon (blue), bimagnon (purple), and the orbital excitation near 0.4~eV (grey solid line), together with a second-order polynomial background (grey dashed line). (e),(f) Extracted peak energies along $(h,h)$ and $(h,0)$ directions. The calculated spin-wave branches use the parameters reported for \LNOftt{}~\cite{chan_2026_collective}. The inset in (e) shows the raw RIXS intensity integrated over $[0,200]$~meV. The momentum trajectories are indicated in (f).}
    \label{fig:fig4}
\end{figure}

\PNOftt{} single crystals were grown using the high-pressure optical floating zone method, as described in Ref.~\onlinecite{zhang_bulk_2025}.
The Ni $L_3$-edge and O $K$-edge RIXS experiments were carried out at the TPS 41A beamline at the National Synchrotron Radiation Research Center
(NSRRC)~\cite{singh_development_2021}.
Samples were aligned \textit{ex situ} using Laue X-ray diffraction (see Supplementary Fig.~1) and cleaved in the load-lock chamber.
Momentum transfer is expressed as $\mathbf{Q}=(h,k,l)$ in reciprocal lattice units (r.l.u.), corresponding to the wave vector $(2\pi h/a,2\pi k/b,2\pi l/c)$, where $a=b=3.83$~\AA{} and $c=27.56$~\AA{} are the pseudo-tetragonal lattice parameters.
The scattering angle is fixed at $2\Theta = 150^{\circ}$. The in-plane component of momentum transfer $\mathbf{Q_{\parallel}}=(h,k)$ is controlled by varying the incident angle $\theta$ and sample azimuthal angle $\phi$.
Momentum-dependent RIXS measurements at the Ni $L_3$- and O $K$-edges were performed at incident photon energies of 848.6 and 528.2~eV, respectively.
The energy resolution, determined from the full width at half maximum of the elastic scattering from silver paste or amorphous carbon, was 81 (23.6)~meV at the Ni $L_3$-edge (O $K$-edge).
RIXS intensities were normalized to the weight of the $dd$ excitations, as in Refs.~\cite{ghiringhelli_long-range_2012,yan_persistent_2026,wang_magnon_2024}. All data were collected at $30$~K.\

The O $K$-edge XAS spectrum of \PNOftt{} [Fig.~\ref{fig:fig1}(c)] exhibits a prominent prepeak characteristic of oxygen ligand holes, as also observed in \LNOftt{}~\cite{He_layer_2026,zhang_distinct_2025,chan_2026_collective}. At normal incidence, the prepeak primarily reflects O $p_{x,y}$ states hybridized with Ni $d_{x^2-y^2}$ orbitals~\cite{zhang_distinct_2025}. Its greater intensity in \PNOftt{} indicates stronger Ni--O hybridization within the plane, possibly due to the smaller in-plane lattice constants of \PNOftt{}. At the Ni $L_3$-edge, across the XAS peak centered at $848.8$~eV [Fig.~\ref{fig:fig1}(d)], RIXS intensity maps [Fig.~\ref{fig:fig1}(e),(f)] reveal $dd$ excitations around $1.1$~eV and a strong fluorescence-like continuum extending to higher energy loss. 
Compared with \LNOftt{}~\cite{chan_2026_collective}, \PNOftt{} exhibits enhanced fluorescence-like spectral weight relative to the $dd$ excitations. This contrast may be related to differences in orbital-dependent electronic coherence, as suggested by recent ARPES observations of reduced $d_{z^2}$ coherence in \PNOftt{}~\cite{li_orbital_differentiation_2026}.
The low-energy response resonates near 848.5~eV [purple line in Fig.~\ref{fig:fig1}(d)] and varies with incident polarization [Fig.~\ref{fig:fig1}(g),(h)], motivating a closer examination of the underlying excitations and their momentum dependence.

The RIXS spectra in Fig.~\ref{fig:fig2} resolve two groups of orbital excitations near 1.1 and 1.6~eV at both the O $K$- and Ni $L_3$-edges. Their similar energies, despite pronounced differences in relative intensity, indicate strong Ni--O hybridization. The 1.1~eV feature is associated with $dd$ transitions between the $e_g$ and $t_{2g}$ states, while the 1.6~eV feature involves hybridized states with different Ni $3d$ and O $2p$ orbital character~\cite{chen_electronic_2024}. Compared with bilayer nickelates, the broader $dd$ excitations may reflect the higher hole concentration in the Ni $3d$ orbitals and the inequivalent local environments of the inner and outer NiO$_6$ layers~\cite{tenhuisen_magnetic_2025}. Their relative intensities also differ between the $(h,0)$ and $(h,h)$ scans at the Ni $L_3$-edge, possibly because of the different scattering geometries. At higher energy loss, charge-transfer (CT) excitations dominate the O $K$-edge response near 3~eV.

The Ni $L_3$-edge quasielastic response along $(h,h)$ shows a more pronounced momentum dependence. Its intensity varies only weakly near $\Gamma$ but increases rapidly at larger momenta, consistent with a contribution from the reported spin-density-wave order at a slightly incommensurate wave vector near $(1/3,1/3)$~\cite{zhang_intertwined_2020,samarakoon_bootstrapped_2023}.

At the O $K$-edge prepeak energy, the broad response near 0.4~eV is prominent in both compounds, whereas the 1.1~eV feature is weaker in \PNOftt{} [Fig.~\ref{fig:fig3}(a),(b)]. Based on previous polarization-dependent O $K$-edge RIXS study of \LNOftt{}, the former is associated with planar O $p_{x,y}$--Ni $d_{x^2-y^2}$ hybridized states, while the latter involves out-of-plane orbital states with Ni $d_{z^2}$ and apical O $p_z$ character~\cite{zhang_distinct_2025}. Combined with the enhanced in-plane XAS prepeak, this contrast supports distinct changes in the planar and out-of-plane hybridization channels upon rare-earth substitution.

At lower energy loss, two inelastic features are resolved below 0.2~eV [Fig.~\ref{fig:fig3}(c)--(f)]. We fit the RIXS spectra over $[-0.2,1.6]$~eV using five Gaussian components for the elastic line, the two low-energy features, and broad excitations near 0.4 and 1.1~eV, together with a linear background (Supplementary Note~3). The extracted low-energy peak positions show negligible dispersion along $(h,0)$ [Fig.~\ref{fig:fig3}(g)], with mean energies $\omega_{\mathcal{O}1}=39.0\pm2.7$~meV and $\omega_{\mathcal{O}2}=109.6\pm8.7$~meV for \PNOftt{}. The corresponding excitation energies in \LNOftt{} (solid markers) agree with these values within uncertainty.
The lower-energy feature lies close to the bond-buckling phonon previously reported in \LNOftt{}~\cite{He_layer_2026}, and its flat dispersion supports an optical-phonon assignment. The single-phonon RIXS intensity is approximately proportional to the squared electron--phonon coupling (EPC) matrix element, $I_{\mathrm{ph}}(\mathbf{q})\propto |M(\mathbf{q})|^2$. RIXS therefore provides a unique probe of momentum- and mode-resolved EPC~\cite{devereaux_directly_2016,braicovich_determining_2020,hong_unveiling_2026,wang_charge_2021}. The extracted phonon spectral weight along $(h,0)$ follows a $\cos^2(\pi h)$ dependence [Fig.~\ref{fig:fig3}(h)], consistent with the calculated momentum dependence of a bond-buckling mode~\cite{devereaux_directly_2016,braicovich_determining_2020}.
The feature at $\sim110$--$120$~meV is assigned to a bimagnon response, as further discussed below based on the Ni $L_3$-edge data. 

The Ni $L_3$-edge spectra measured with $\pi$-polarized incidence reveal two low-energy features [Fig.~\ref{fig:fig4}(a)--(d)]. The lower-energy excitation disperses up to about 60~meV, while a broader feature lies near 120~meV. An additional peak near 0.4~eV is assigned to an intra-$e_g$ excitation~\cite{chen_electronic_2024,chan_2026_collective}.
The dispersion of the lower-energy mode is qualitatively captured by linear-spin-wave calculations using the model and exchange parameters established for \LNOftt{} [Fig.~\ref{fig:fig4}(e),(f)]~\cite{chan_2026_collective}. This agreement indicates comparable magnetic energy scales in the two trilayer compounds. 
Consistent with magnetic order near $(1/3,1/3)$, the quasielastic scattering intensity progressively increases as this wave vector is approached [Fig.~\ref{fig:fig2}(b)], a trend also reflected in the integrated low-energy RIXS intensity [inset of Fig.~\ref{fig:fig4}(e)].
The enhanced quasielastic scattering and finite energy resolution make it difficult to resolve the low-energy magnetic excitations near the ordering wave vector. Nevertheless, their overall bandwidth of approximately 60~meV remains well determined.

The broader feature has a mean energy of $\omega_{\mathcal{N}2}=122.6\pm4.8$~meV, approximately twice the bandwidth of the lower mode. Its energy is also close to that of the O $K$-edge excitation at $\omega_{\mathcal{O}2}$, supporting a common bimagnon assignment. The O $K$-edge probes two-spin excitations through ligand states hybridized with Ni orbitals, complementing the magnetic response measured at the Ni $L_3$-edge.

The combined XAS and RIXS results reveal an orbital-dependent change of Ni--O hybridization between \LNOftt{} and \PNOftt{}, while their magnetic energy scales remain comparable. The enhanced in-plane XAS prepeak signals stronger planar O $p_{x,y}$--Ni $d_{x^2-y^2}$ hybridization in \PNOftt{}. Its smaller in-plane lattice constants may favor this enhancement through increased Ni--O overlap. By contrast, the weaker 1.1~eV response indicates reduced Ni $d_{z^2}$--apical O $p_z$ hybridization. 
The opposite trends highlight how rare-earth substitution may affect the two orbital channels differently.
The smaller Pr$^{3+}$ ionic radius favors greater octahedral tilting and a smaller interlayer Ni--O--Ni bond angle [Fig.~\ref{fig:fig1}(a)], which may account for the weaker Ni $d_{z^2}$--O $p_z$ hybridization. Within a strong-coupling picture, this reduced hybridization would slightly weaken the interlayer superexchange coupling in \PNOftt{}.
Future INS measurements with higher energy resolution could resolve subtle differences in the interlayer exchange and help clarify the microscopic picture of magnetism in trilayer nickelates.

The lattice response provides another common feature. Both trilayer compounds exhibit a pronounced bond-buckling response near 40--50~meV, indicating dominant EPC involving this mode. 
By contrast, bilayer \LNOfts{} exhibits additionally a pronounced bond-stretching mode near 70~meV~\cite{He_layer_2026}, as also observed in cuprates~\cite{braicovich_determining_2020,wang_charge_2021,hong_unveiling_2026}. These differences explain the distinct EPC strengths inferred from ultrafast measurements of bilayer and trilayer nickelates~\cite{li_ultrafast_2025}.
Theoretical calculations for pressurized bilayer nickelates find that coupling to out-of-plane oxygen vibrations can cooperate with electronic interactions to enhance interlayer pairing involving $d_{z^2}$ states, whereas in-plane coupling has a much smaller effect~\cite{zhan_cooperation_2025}. Our results provide mode- and momentum-resolved information on EPC for extending these theoretical studies to trilayer nickelates and clarifying its role in superconductivity and density-wave order.

The appreciably different optimal $T_c$ values of \PNOftt{} and \LNOftt{} motivate consideration of factors beyond their comparable magnetic energy scales. One factor that may influence $T_c$ is the competition between superconductivity and density waves. Ultrafast spectroscopy measurements on \LNOftt{} observe the collapse of the density-wave state before superconductivity emerges under pressure~ \cite{xu_collapse_2025}. 
Recent RIXS studies of superconducting bilayer nickelate films report suppressed spin-density-wave order but persistent magnetic excitations~\cite{zhang_hybridization_2026,chen_delocalization_2026}. In the trilayer compounds, ARPES measurements reveal a smaller density-wave gap in \PNOftt{} than in \LNOftt{}~\cite{li_orbital_differentiation_2026}. Such a difference in electronic reconstruction due to density-wave ordering may also influence the competition with superconductivity. 

Furthermore, our results show that rare-earth substitution affects in-plane and out-of-plane Ni--O hybridization differently, leading to orbital-dependent changes in the electronic structure. Theoretical studies of bilayer La$_3$Ni$_2$O$_7$ also highlight the roles of interorbital hybridization and orbital filling in superconducting pairing and phase coherence~\cite{qin_high-tc_2023,wang_highly_2025}. 
Future measurements that track magnetic excitations, density-wave orders, and orbital coherence in trilayer nickelates entering the superconducting regime will be essential for determining how these ingredients jointly influence $T_c$.\\

\noindent\textit{Note added.} While finalizing this manuscript, we became aware of an independent RIXS study reporting consistent observations of orbital and magnetic excitations in Pr$_4$Ni$_3$O$_{10}$~\cite{pno_multiorbital_anisotropy}.\\

\textit{Acknowledgments} -- The work at CUHK is supported by the Research Grants Council of Hong Kong (CUHK 24306223, CUHK 14305926), the Guangdong Provincial Quantum Science Strategic Initiative (GDZX2401012), CUHK Direct Grant (4053671, 4053791), and the 1+1+1 CUHK-CUHK(SZ)-GDSTC Joint Collaboration Fund (2025A0505000079). The work at Fudan University is supported by the National Key R\&D Program of China (Grant No. 2022YFA1403202), the Key Program of the National Natural Science Foundation of China (Grant No. 12234006), the Shanghai Municipal Science and Technology Project (Grant Nos. 25DZ3008100 and 2019SHZDZX01), and the Quantum Science and Technology-National Science and Technology Major Project (Grant No. 2024ZD0300103).\\

\end{document}